%% file: main.tex
\pdfoutput=1
\documentclass[conference]{IEEEtran}
\IEEEoverridecommandlockouts

\usepackage{cite}
\usepackage{amsmath,amssymb,amsfonts}
\usepackage{graphicx}
\usepackage{textcomp}
\usepackage{xcolor}
\usepackage{booktabs}
\usepackage[hyphens]{url}
\usepackage{hyperref}

\input{numbers}

\newcommand{\PaperTitle}{Do Bitcoin Holders Move Quantum-Exposed Coins?}
\newcommand{\PaperSubtitle}{Evidence from Key-Level Exposure and Flows, 2009--2026}

\hypersetup{pdftitle={\PaperTitle{} \PaperSubtitle}, pdfauthor={Saurabh Kumar, Marisha Sahay}}

\begin{document}

\title{\PaperTitle\\
{\LARGE \PaperSubtitle}}

\author{
\IEEEauthorblockN{Saurabh Kumar, Marisha Sahay}
\IEEEauthorblockA{Bitcoin Data Labs\\
\{sorukumar, marishasahay\}@bitcoindatalabs.org}
}

\maketitle
\thispagestyle{plain}
\pagestyle{plain}

\begin{abstract}
\input{sections/abstract}
\end{abstract}


\input{sections/introduction}
\input{sections/background}
\input{sections/data}
\input{sections/methods}
\section{Results}
\label{sec:results}
\input{sections/results_validation}

\input{sections/results_series}
\input{sections/results_survival}
\input{sections/results_milestones}
\input{sections/results_exits}
\input{sections/results_nofork}

\input{sections/discussion}

\input{sections/conclusion}

\bibliographystyle{IEEEtran}
\bibliography{references}

\end{document}

%% file: numbers.tex
\newcommand{\RefBabbushQubits}{1{,}200}
\newcommand{\RefBabbushToffoliM}{90}
\newcommand{\RefBabbushPhysical}{500{,}000}
\newcommand{\RefBipThreeSixOneBlocks}{160{,}000}
\newcommand{\RefDuncanDualFormKeys}{5{,}011}
\newcommand{\RefBYearsBtc}{7{,}174{,}934}
\newcommand{\RefBYearsShare}{35.67}
\newcommand{\RefBYearsNovThirtyBtc}{7{,}230{,}708}

\newcommand{\RefUnspendableBtc}{150}
\newcommand{\RefSubsidyInitialBtc}{50}
\newcommand{\PinTip}{978{,}255}
\newcommand{\PinDate}{30 November 2026}
\newcommand{\PinRqFive}{980{,}056}
\newcommand{\RefRqFiveStart}{958{,}000}
\newcommand{\RefRqFiveMinBytes}{1{,}500}
\newcommand{\RefRqFiveMinBytesWsh}{1{,}000}
\newcommand{\RefRqFiveMinSigs}{10}
\newcommand{\NMonths}{215}
\newcommand{\PinDuncan}{975{,}019}
\newcommand{\PinSec}{977{,}301}
\newcommand{\PinShrid}{978{,}760}
\newcommand{\RefBandLo}{1}
\newcommand{\RefBandHi}{100}
\newcommand{\RefDormantDays}{365}
\newcommand{\RefBootReps}{399}
\newcommand{\RefBootBlock}{7}
\newcommand{\RefHacLags}{7}
\newcommand{\RefPlaceboGap}{35}
\newcommand{\RefCjInputs}{5}
\newcommand{\RefCjEqual}{3}
\newcommand{\RefCjSats}{10{,}000}
\newcommand{\SupplyBtc}{20{,}119{,}319.85}
\newcommand{\UtxoCount}{162{,}327{,}421}
\newcommand{\OutputsCreated}{3{,}744{,}895{,}095}
\newcommand{\XcDuncanOursBtc}{7{,}164{,}124.05}
\newcommand{\RefDuncanExposedBtc}{7{,}164{,}754.12}
\newcommand{\RefDuncanUnspentBtc}{20{,}109{,}207.36}
\newcommand{\RefDuncanShare}{35.6}
\newcommand{\XcDuncanGapBtc}{630.07}
\newcommand{\XcGrossShortBtc}{739.59}
\newcommand{\XcDuncanGapPct}{0.009}
\newcommand{\XcShridGapBtc}{3{,}865}
\newcommand{\XcShridGapPct}{0.05}
\newcommand{\XcNovAddrBtc}{7{,}230{,}775}
\newcommand{\XcKeyUpliftBtc}{5{,}000.30}
\newcommand{\XcKeyUpliftOutputs}{247{,}541}
\newcommand{\XcTapFilterOutputs}{18}
\newcommand{\XcTapFilterBtc}{0.00488807}
\newcommand{\XcTapCrossOutputs}{one}
\newcommand{\XcWhaleShare}{35.92}
\newcommand{\XcWhaleShareAddr}{35.89}
\newcommand{\SwFiftyMonth}{October 2019}
\newcommand{\SwNinetyMonth}{May 2023}

\newcommand{\PreSegwitBtc}{9.85}
\newcommand{\PreSegwitShare}{48.96}
\newcommand{\LegacyShare}{30.9}
\newcommand{\CondHalfPkh}{1.65}
\newcommand{\CondHalfWpkh}{1.95}
\newcommand{\CondHalfWsh}{0.49}
\newcommand{\CondHalfSh}{1.00}

\newcommand{\CondFiveWpkh}{26.9}
\newcommand{\CondFivePkh}{18.1}
\newcommand{\CondTenPkh}{11.5}
\newcommand{\CondTenPk}{64.5}
\newcommand{\CondPkMaxYears}{17.6}
\newcommand{\CondPkCoinbasePct}{97}
\newcommand{\CondHalfPkNoCb}{0.27}
\newcommand{\TrUtxoM}{52.4}
\newcommand{\TrUtxoShare}{32.3}
\newcommand{\TrBtc}{217{,}940}
\newcommand{\TrSupplyShare}{1.08}
\newcommand{\NfBareOutputs}{45}
\newcommand{\NfSegwitSpends}{5{,}524}
\newcommand{\NfAllCount}{5{,}569}
\newcommand{\NfTotalBtc}{0.2098}
\newcommand{\NfFirstSegwitHeight}{978{,}237}

\newcommand{\NfSegwitVbytes}{6{,}239{,}504}
\newcommand{\NfBlockEquiv}{6.24}
\newcommand{\NfSegwitBtc}{0.1853}
\newcommand{\NfSegwitMedianSats}{1{,}500}
\newcommand{\NfOpLimit}{201}
\newcommand{\NfReusedLocks}{nine}
\newcommand{\NfReusePayments}{122}
\newcommand{\NfReuseSats}{398{,}349}
\newcommand{\NfReuseAfterSpend}{113}
\newcommand{\NfDistinctLocks}{5{,}517}
\newcommand{\NfDoubleSpentLocks}{six}
\newcommand{\NfRepeatSpends}{seven}
\newcommand{\NfMaxSpendsLock}{three}
\newcommand{\NfDecEightSpends}{2{,}273}
\newcommand{\NfDecNineSpends}{1{,}812}
\newcommand{\NfDecEightNineSpends}{4{,}085}
\newcommand{\NfDistinctWshLengths}{ten}
\newcommand{\NfDestNonOpret}{8{,}570}
\newcommand{\NfDestTr}{6{,}555}
\newcommand{\NfBareUnspent}{four}
\newcommand{\NfDestTrValShare}{75.9}
\newcommand{\NfDestWpkhValShare}{21.6}
\newcommand{\NfDestTrShare}{76.5}

\newcommand{\ExpBtc}{7{,}235{,}766}
\newcommand{\ExpMBtc}{7.24}
\newcommand{\ExpShare}{35.96}
\newcommand{\UndetBtc}{2{,}618}
\newcommand{\CeilShare}{35.98}
\newcommand{\OnSpendShare}{64.0}

\newcommand{\ExpPkMBtc}{1.71}

\newcommand{\ExpTrMBtc}{0.22}

\newcommand{\ExpPkhOfType}{25.8}

\newcommand{\ExpWpkhMBtc}{2.20}

\newcommand{\ExpWshOfType}{45.7}

\newcommand{\ExpHashMBtc}{5.30}
\newcommand{\ExpHashOfExp}{73.3}

\newcommand{\ExpShareDecNine}{93.1}
\newcommand{\ExpChgMBtc}{1.30}
\newcommand{\SupplyChgMBtc}{0.53}

\newcommand{\ExpChgTrMBtc}{0.17}

\newcommand{\ExpDropPkhMBtc}{0.30}
\newcommand{\UnspDropPkhMBtc}{3.60}
\newcommand{\ExpChgWpkhMBtc}{1.38}
\newcommand{\UnspChgWpkhMBtc}{3.88}

\newcommand{\ExpDropShMBtc}{0.23}

\newcommand{\ExpChgWshMBtc}{0.29}

\newcommand{\ExpShareMin}{29.0}
\newcommand{\ExpShareMinMonth}{January 2021}

\newcommand{\FlowMonths}{35}

\newcommand{\FlowCMBtc}{588}
\newcommand{\FlowXMBtc}{592}
\newcommand{\FlowRMBtc}{5.79}
\newcommand{\FlowXMinusCMBtc}{4.49}
\newcommand{\FlowCHashShare}{90}
\newcommand{\FlowXDormMBtc}{2.85}
\newcommand{\FlowRDormMBtc}{0.58}

\newcommand{\ExpDormMBtc}{4.19}
\newcommand{\ExpDormOfExp}{57.9}

\newcommand{\BandGeHundredExpMBtc}{4.16}
\newcommand{\BandGeHundredOfExp}{57.5}
\newcommand{\BandGeHundredExpOfBand}{36.0}

\newcommand{\MsBipTrRatio}{4.85}
\newcommand{\MsBipTrP}{0.064}
\newcommand{\MsBipTrHolm}{0.77}

\newcommand{\MsHolmRejections}{zero}
\newcommand{\MsTests}{12}
\newcommand{\MsMdeMin}{123}
\newcommand{\MsMdeMax}{1{,}154}
\newcommand{\NPlaceboDates}{7}
\newcommand{\MsSparseCells}{four}

\newcommand{\MsPkMaxDays}{2}
\newcommand{\MsJointTrRatio}{7.78}
\newcommand{\MsJointTrLo}{1.30}
\newcommand{\MsJointTrHi}{18.12}
\newcommand{\MsJointTrP}{0.0042}
\newcommand{\MsJointTrHacRatio}{2.57}
\newcommand{\MsJointTrHacP}{0.056}
\newcommand{\MsJointTrPreBtc}{3.0}
\newcommand{\MsJointTrPostBtc}{18.3}

\newcommand{\XpSunsetRhRatio}{2.81}
\newcommand{\XpSunsetRhP}{0.036}
\newcommand{\MsJointTrMde}{645}
\newcommand{\MsJointTrHolmThirteen}{0.055}
\newcommand{\PbJointTrN}{seven}
\newcommand{\PbJointTrCount}{two}
\newcommand{\MsCiHiMax}{14.94}

\newcommand{\ScNistRhVinRatio}{2.61}
\newcommand{\ScNistRhVinP}{0.0031}

\newcommand{\ScBabbushRhVinRatio}{3.29}
\newcommand{\ScBabbushRhVinP}{0.0077}

\newcommand{\ScBipTrVinRatio}{15.61}

\newcommand{\ScBipRhVinRatio}{2.90}

\newcommand{\ScSigCount}{five}
\newcommand{\ScCells}{24}
\newcommand{\ScVinSigCount}{four}

\newcommand{\RbJointTrFixedRatio}{7.77}

\newcommand{\RbJointTrPriceRatio}{6.71}

\newcommand{\RbJointTrDropTenRatio}{2.54}

\newcommand{\RbSunsetRhDropTenRatio}{1.37}

\newcommand{\PbTrN}{seven}

\newcommand{\PbTrBipCount}{two}

\newcommand{\ExFocusBtc}{29{,}078}
\newcommand{\ExFocusTxs}{219{,}237}

\newcommand{\ExFocusDestWpkh}{58.1}

\newcommand{\ExFocusClustersA}{118{,}161}

\newcommand{\ExFocusTopFiveA}{44.2}

\newcommand{\ExFocusClustersB}{94{,}087}

\newcommand{\ExFocusCjTxs}{1{,}886}
\newcommand{\ExFocusCjBtc}{2{,}760}
\newcommand{\ExFocusToHashShare}{62.7}
\newcommand{\ExFocusFreshDay}{37.6}
\newcommand{\ExFocusFreshCut}{30.4}

\newcommand{\ExBaseTopFiveA}{33.4}

\newcommand{\ExBaseCjBtc}{151}
\newcommand{\ExBaseToHashShare}{22.9}

\newcommand{\ExBaseMonths}{28}
\newcommand{\ExFocusPerMonthBtc}{4{,}154}
\newcommand{\ExBasePerMonthBtc}{1{,}417}
\newcommand{\ExBaseRatePct}{4.9}
\newcommand{\ExFocusRatePct}{6.4}
\newcommand{\ExJanAprRatePct}{6.8}
\newcommand{\ExRateStockRatio}{1.3}
\newcommand{\ExBaseStockAvgBtc}{28{,}831}
\newcommand{\ExFocusStockAvgBtc}{64{,}532}

\newcommand{\ExJulShareOfFocus}{42}
\newcommand{\ExFocusTopThreeA}{29.3}
\newcommand{\ExBaseTopThreeA}{29.3}
\newcommand{\ExPeakMonth}{July 2026}

\newcommand{\ExPeakDestWpkh}{79}
\newcommand{\ExPeakFreshDay}{1}

\newcommand{\ExFocusNotFreshDay}{62.4}

\newcommand{\PcTip}{980{,}056}
\newcommand{\PcDate}{13 December 2026}
\newcommand{\PcDecNineTip}{979{,}480}
\newcommand{\PcDays}{13}
\newcommand{\PcDecOneExpShare}{35.99}

\newcommand{\PcDecNineExpShare}{34.02}
\newcommand{\PcDecNineDropBtc}{390{,}565}

\newcommand{\PcExpMBtc}{6.36}
\newcommand{\PcExpShare}{31.59}
\newcommand{\PcDropBtc}{878{,}277}
\newcommand{\PcDropPp}{4.37}

\newcommand{\PcDormMBtc}{3.61}
\newcommand{\PcDormOfExp}{56.8}

\newcommand{\PcGeHundredDropBtc}{810{,}058}
\newcommand{\PcGeHundredShareOfDrop}{92.2}
\newcommand{\PcGeHundredExpOfBand}{28.9}
\newcommand{\PcLtOneDropBtc}{1{,}744}
\newcommand{\PcLtOneShareOfDrop}{0.2}
\newcommand{\PcHashDropBtc}{809{,}460}
\newcommand{\PcHashShareOfDrop}{92.2}
\newcommand{\PcShDropBtc}{561{,}705}
\newcommand{\PcPkhDropBtc}{179{,}198}

\newcommand{\PcTrDropBtc}{48{,}564}
\newcommand{\PcTrDropPct}{22.3}
\newcommand{\PcTrPreLedgerDropBtc}{29{,}831}
\newcommand{\PcTrPostLedgerDropBtc}{18{,}733}

\newcommand{\PcPkMBtc}{1.69}
\newcommand{\PcPkDropBtc}{20{,}250}
\newcommand{\PcPkDropPct}{1.2}
\newcommand{\PcPkRemPct}{98.8}
\newcommand{\PcPkCbOutputs}{405}

\newcommand{\PcPkCbFreshPct}{100.0}
\newcommand{\PcPkCbWshPct}{91.3}
\newcommand{\PcPkCbWpkhPct}{8.7}

%% file: sections/abstract.tex
A large quantum computer could derive a Bitcoin private key from its public key, and coins whose key is already on
the ledger would be the first at risk. Counts of those coins exist as snapshots and address-level series, but none
separates the flows into and out of the exposed stock or tests whether holders moved as the threat drew closer. We
assign every output an exposure height under the draft standard BIP~362, matching keys rather than addresses, and
follow the exposed stock month by month from 2009 to November 2026. Our count is within \XcDuncanGapPct\% of an
independent key-level count. Through \PinDate{}, most exposed value had not moved, and the stock was growing. It held
\ExpMBtc~million~BTC (\ExpShare\% of supply), up from \ExpShareMin\% in \ExpShareMinMonth{}, mostly in reused
SegWit outputs exposed in place by other spends. Across \MsTests{} pre-registered milestone tests from 2024 to 2026,
no increase in moves to fresh keys survives multiple-testing correction, and dormant early \texttt{P2PK} coins almost
never moved. In a post-cut check through \PcDate{}, after a U.S.\ government advisory and developer statements, the
exposed stock fell by \PcDropBtc~BTC to \PcExpMBtc~million~BTC (\PcExpShare\%). Outputs of at least \RefBandHi~BTC
(\PcGeHundredShareOfDrop\% of that drop) and reused hash-based formats (\PcHashShareOfDrop\%) drove the decline,
while \PcPkRemPct\% of \texttt{P2PK} stayed unspent. Stopping address reuse shrinks most current exposure without a
soft fork, yet roughly a third of supply stays in dormant coins.

%% file: sections/introduction.tex
\section{Introduction}
\label{sec:intro}

Bitcoin is a payment system in which ownership is a signature: an output can be spent by whoever can sign for the
key it names. Every signature in use rests on the elliptic-curve discrete logarithm, which Shor's algorithm would
break on a large enough quantum computer. Coins whose public key is already on the ledger would be the first at
risk, because an attacker could derive the private key without waiting for the owner to spend. Recent estimates put
that machine at fewer than \RefBabbushQubits{} logical qubits~\cite{babbush2026prxq}. A proposed upgrade, BIP~361, would phase out
today's signatures in two steps, after which coins that have not moved could be spent only through a rescue
protocol~\cite{bip361}.

The size of the exposed stock is known from point-in-time counts and an address-level
series~\cite{duncan2026delving,shridlock2026delving,bitcoinyears2026}. They agree that a little over a third of the
supply is exposed. They do not separate the flows into and out of the stock, and they do not test whether holders reacted as the
threat drew closer. A sunset depends on those answers, because it assumes that holders will move.

We assign every spendable output created up to block \PinTip{} (\PinDate) an exposure height under the definitions of
the draft standard BIP~362~\cite{bip362}, matching keys rather than addresses, and build the exposed stock and its
flows for each of \NMonths{} months. At the block where an independent key-level count was published, our count
differs from it by \XcDuncanGapPct\% of its value. On that base we ask how large the exposed stock is and where it
comes from, how long stored coins stay in their format, whether dormant exposed coins moved to protected outputs
after four milestones of 2024--2026, and who spent dormant Taproot coins after BIP~361 was merged. We also count the
post-quantum constructions that need no soft fork on mainnet.

Through the \PinDate{} cut, most exposed value had not moved, and the exposed stock was growing; a descriptive check
through \PcDate{} records a sharp rotation of large outputs that still left almost a third of the supply exposed. Our
findings:
\begin{itemize}
\item The exposed stock held \ExpMBtc~million~BTC (\ExpShare\% of the supply) at the \PinDate{} cut. Its share rose
from \ExpShareMin\% in \ExpShareMinMonth{}, mostly in reused SegWit outputs. The key-level flows show that it grew
because keys and scripts of unspent outputs were revealed elsewhere, not through new payments to public keys
(Section~\ref{sec:res:series}).
\item Half of the value stored for a year in \texttt{P2PKH} outputs was spent within \CondHalfPkh{}~years, but
\CondTenPkh\% was still in place after ten, and dormant \texttt{P2PK} value hardly moves
(Section~\ref{sec:res:survival}).
\item No pre-registered milestone test shows a change in protective outflows that survives Holm's correction. The
largest jump---a \MsJointTrRatio{}$\times$ rise in dormant Taproot moves to fresh keys around the March--April 2026
quantum-resource paper~\cite{babbush2026prxq} and BIP~361 merge---fails robustness and placebo checks. Total dormant spending of reused-key outputs rose after three milestones
(Section~\ref{sec:res:milestones}).
\item Dormant Taproot coins were spent faster after the merge mainly because there were more of them: per bitcoin of
dormant stock the rate rose by a ratio of \ExRateStockRatio. Most of the value that reached hash-based outputs went
to keys that were already public (Section~\ref{sec:res:exits}).
\item Three post-quantum schemes that need no soft fork (QSB, PQB and PQSB) work on mainnet, but at tiny scale:
\NfAllCount{} bare outputs and \texttt{P2WSH} spends carrying \NfTotalBtc~BTC through \PcDate{}. Every spend executes ECDSA checks that a sunset would have to address, and
\NfDoubleSpentLocks{} one-time locks were already spent more than once (Section~\ref{sec:res:nofork}).
\item In a descriptive post-cut check over 1--\PcDate{}, after a U.S.\ government post-quantum advisory and developer
statements, the exposed stock fell by \PcDropBtc~BTC to \PcExpMBtc~million~BTC (\PcExpShare\%). Outputs of at least
\RefBandHi~BTC (\PcGeHundredShareOfDrop\% of the drop) and reused hash-based formats (\PcHashShareOfDrop\%) drove the decline, while
\PcPkRemPct\% of \texttt{P2PK} stayed unspent (Section~\ref{sec:postcut}).
\end{itemize}

This paper continues our measurements of how Bitcoin's operators and holders respond to security events: how
Lightning operators patch software~\cite{kumar2026upgradedynamics,kumar2026clientdiversity} and how holders rotate
keys after key-compromise disclosures~\cite{kumar2026coldstorage}. It applies the event-study design of the last to
post-quantum milestones. Section~\ref{sec:background} describes how keys reach the ledger and the migration
proposals, Sections~\ref{sec:data} and~\ref{sec:methods} the data and methods, Section~\ref{sec:results} the results
and Section~\ref{sec:discussion} what they mean for a migration.

%% file: sections/background.tex
\section{Background and related work}
\label{sec:background}

\subsection{How public keys reach the ledger}
Every Bitcoin signature today is an ECDSA or Schnorr signature over the secp256k1 curve. Their security rests on
the hardness of the elliptic-curve discrete logarithm: from a public key, nobody can compute the private key. Shor's
algorithm, run on a large enough quantum computer, would remove that assumption. Babbush et al.\ estimate that a
256-bit elliptic-curve key could be broken with fewer than \RefBabbushQubits{} logical qubits and fewer than
\RefBabbushToffoliM{}~million Toffoli gates, in minutes on hardware with fewer than \RefBabbushPhysical{} physical
qubits~\cite{babbush2026prxq}. No such machine exists; the estimates matter because they set how much warning holders
may get.

An attacker needs the public key. Some output types put it on the ledger when the coins arrive: pay-to-public-key
(\texttt{P2PK}, Bitcoin's early 2009--2010 mining format), bare multisignature, and Taproot (\texttt{P2TR}), whose
32-byte output key is itself a public key. The hash-based types---single-key \texttt{P2PKH} and SegWit
\texttt{P2WPKH}, and script or multisig \texttt{P2SH} and SegWit \texttt{P2WSH}---show only a hash of the key or
script until the output is spent; the spend then publishes the key or script, and any other output that pays to
the same hash is exposed from that block on. Keys also reach the ledger through other routes: a key reused across
output types, a script revealed in one format and paid to in another, or a Taproot script path that names a key.
BIP~360 calls exposure on the ledger \emph{long} exposure, and exposure while a spend waits in the mempool
\emph{short} exposure~\cite{bip360}.

BIP~362 turns these routes into four levels for an unspent output~\cite{bip362}: \texttt{EXPOSED\_AT\_REST} (a key
or script it commits to is on the ledger, or its type shows the key), \texttt{EXPOSED\_ON\_SPEND} (a hash-based
output whose key or script has never appeared), \texttt{NOT\_EXPOSED} (reserved for future output types that require
a post-quantum signature), and \texttt{UNDETERMINED}. A level is assigned only when the data establish it; anything
else is \texttt{UNDETERMINED}. We use these definitions, pinned to the draft's version~0.8.1, with one departure
named in Section~\ref{sec:methods}.

\subsection{Migration proposals}
Moving coins to a post-quantum output type needs one first. BIP~360 specifies pay-to-Merkle-root (P2MR), an output
with no key path~\cite{bip360}. On 2~December 2026 the U.S.\ National Security Agency issued an advisory urging an
immediate push toward post-quantum cryptography following disclosures of cryptanalysis advances~\cite{nsa2026pqc}.
The next day nine Bitcoin developers declared post-quantum signatures their top priority and set a target of late
January 2027 for concrete proposals~\cite{delving2026joint}; four days later ten developers outlined a Merkle-tree output type
combining hash-based (SHRINCS) leaves with a larger elliptic curve (P-521) that a soft fork could disable without
disturbing the hash-based path~\cite{poinsot2026design}. BIP~361 proposes a sunset for the
existing signatures in two phases: Phase~A, \RefBipThreeSixOneBlocks{} blocks after activation, permits sends only
to post-quantum outputs; Phase~B, two years later, tightens the verification of ECDSA and Schnorr signatures behind a
rescue protocol that lets a holder prove knowledge an attacker would lack, such as a BIP-32 seed~\cite{bip361}. Its authors add that no such protocol is believed possible for \texttt{P2PK}
outputs, which they would leave to a separate proposal. Each
proposal relies on holders moving their coins to a new output type.

Three constructions avoid the soft fork altogether. StarkWare's QSB, Fireblocks' PQB and Espresso's PQSB make a
script accept a spend only with hash-based one-time signatures, using existing opcodes: \texttt{OP\_CHECKSIG} lets the
script read a digest of the transaction, and the signer grinds off-chain for a transaction whose digest satisfies a
puzzle bound to hash commitments~\cite{levy2026qsb,fireblocks2026pqb,espresso2026pqsb}. PQSB's variant fits standard
\texttt{P2WSH} relay. Each lock can be spent once.

\subsection{Related measurements}
Several groups count the exposed stock at a point in time. duncan0k published an exact key-level count at block
\PinDuncan{} with code: \RefDuncanExposedBtc{} of \RefDuncanUnspentBtc{}~BTC (\RefDuncanShare\%) in outputs whose key or
script is public, matching published keys in all six encodings~\cite{duncan2026delving}. A reply recounted it at block
\PinShrid{} with a narrower, address-level rule~\cite{shridlock2026delving}. Bitcoin Years publishes a daily series since
2009 at the address level (structural types, plus addresses that have spent and still hold coins), reporting
\RefBYearsBtc{}~BTC (\RefBYearsShare\%) on 15 November 2026~\cite{bitcoinyears2026}. Glassnode publishes dated
estimates without describing how it detects reuse~\cite{glassnode2026exposed}. St\"utz et al.\ match public keys
rather than addresses to measure key reuse across six cryptocurrencies~\cite{stutz2026reuse}, the matching our
key-level definition also needs. Tenev tests whether quantum theft of exposed coins could be told apart from their
owners' ordinary spending, and finds that ordinary activity already reproduces the patterns a chain watcher would
look for~\cite{tenev2026canary}.

For migration speed, the reference point has been SegWit: Chaincode Labs measured how long SegWit took to reach
most transactions~\cite{chaincode2025quantum}. That counts transactions, not the value that stays behind.

%% file: sections/data.tex
\section{Data}
\label{sec:data}

All measurements come from one copy of the Bitcoin ledger, extracted from a Bitcoin Core node into columnar files:
every block, transaction, output and input, each output linked to the input that spends it, and, for every input,
the public keys and revealed scripts it publishes. The extraction covers blocks 0 to \PinRqFive{} (\PcDate{})
and is pinned by a manifest hash; blocks at these heights do not change, so later syncs reproduce the same files.

The primary cut is block \PinTip{} (\PinDate), the last block of November 2026, which gives \NMonths{} whole months
from January 2009. Three further cuts serve as checkpoints against independent counts: block \PinDuncan, at which
duncan0k published a count~\cite{duncan2026delving}; block \PinSec, the cut of our study of key-compromise disclosures~\cite{kumar2026coldstorage}; and block \PinShrid, at which a second count was
posted~\cite{shridlock2026delving}. The descriptive post-cut check and the census of no-soft-fork constructions run to block \PinRqFive{} (\PcDate{}),
to include the releases and disclosures of early December. The universe is every spendable output: outputs with a positive value that are not
\texttt{OP\_RETURN}, less the genesis coinbase and the two coinbases overwritten under BIP~30 (\RefUnspendableBtc{}~BTC
in all). At the primary cut it holds \SupplyBtc{}~BTC in \UtxoCount{} unspent outputs, out of \OutputsCreated{}
spendable outputs ever created.

Two daily covariates enter the event study: the median of the blocks' average fee rate, from each block's
statistics, and the bitcoin price in US dollars from Coin Metrics' community data. Days are UTC days; a block belongs
to the day of its timestamp, with day boundaries placed at the first block of each day so that heights map to days
monotonically.

We publish aggregates only. Intermediate files that hold key hashes, script hashes or transaction identifiers stay on
the machine that produced them and are not part of the release; the published files hold no addresses, keys,
transaction identifiers or entity labels. The only transactions named anywhere in the project are the public
demonstration transactions of the three no-soft-fork constructions, which their authors announced.

%% file: sections/methods.tex
\section{Methods}
\label{sec:methods}

The questions, cuts, windows, estimators and claim rules below were written down and committed before the
key-level stages ran. Three later decisions are dated in the paper's decision log and named where they apply: the
exact flow and outcome definitions, fixed before the series and event-study stages ran; robustness checks on every
positive result, not only on Holm-significant ones; and a rule, set after seeing the first estimates, that reports
series with very few active days as too sparse. All code is in the paper's repository.

\subsection{Exposure height of every output}
For every spendable output created up to the cut we record its creation height $c$, its spend height $s$ (none if
unspent at the cut) and an exposure height $e$. For \texttt{P2PK}, \texttt{P2TR} and bare multisignature outputs,
$e = c$ (BIP~362's structural condition). For \texttt{P2PKH}, \texttt{P2WPKH}, \texttt{P2SH} and \texttt{P2WSH}
outputs, $e$ is the first height at which the key or script the output commits to appeared on the ledger, or at which
an output with the same script was first spent, whichever is earlier. Nonstandard outputs, unknown witness programs
and pay-to-anchor outputs are \texttt{UNDETERMINED} and are reported on their own.

The first-appearance heights come from a table of every identifier the ledger has published: the hash of every key
in an input (single keys, keys in revealed scripts, and x-only keys in Taproot scripts that are followed by a
signature-checking opcode, which excludes inscription payloads); the hash of every key in a \texttt{P2PK},
bare-multisignature or \texttt{P2TR} output, in all six encodings of its x-coordinate; and the hash of every revealed
redeem and witness script, in both its \texttt{P2SH} and \texttt{P2WSH} forms, together with the
\texttt{P2SH}-wrapped \texttt{P2WPKH} form of every key hash. Our index stores each key only as the hash of the form in which it appeared, so a key seen only as a hash in one
serialization is not linked to the other (duncan0k counts \RefDuncanDualFormKeys{} keys paid in both
forms~\cite{duncan2026delving}), and Taproot internal keys revealed in control blocks are not indexed. Both make our
count a lower bound. One rule departs from BIP~362's text, which counts any key published in a witness: we count a
Taproot script key only when a signature-checking opcode follows it, which keeps inscription payloads out.
Section~\ref{sec:res:validation} reports how much it changes.

\subsection{Stock and flows}
An output is in the exposed stock at height $h$ when $a \le h < s$, where $a = \max(c, e)$. An output whose key first
appears in its own spend is never in the stock: that exposure lasts only while the spend is unconfirmed, BIP~360's
short exposure. With $h_m$ the block before the first block timestamped in the following month, the month-end stock $S_m$ changes by three flows:
\begin{equation}
S_m = S_{m-1} + C_m + R_m - X_m ,
\end{equation}
where $C_m$ is the value of outputs that enter the stock when created (new \texttt{P2PK} and \texttt{P2TR} outputs,
and payments to keys or scripts already public), $R_m$ the value of outputs that enter after creation (a key or
script published while the output sat unspent), and $X_m$ the value of exposed outputs spent. The identity holds to the
satoshi for each of the \NMonths{} months by construction; the pipeline checks it, and checks that the November 2026
stock equals the independent per-type count of the cross-check stage. An output is dormant once \RefDormantDays{} days
have passed since its creation.

\subsection{Value-weighted survival}
For each output type and creation year, we estimate the share of created value still unspent $t$ years after
creation with a value-weighted Kaplan--Meier estimator, censoring at the cut. We report it for all outputs and
conditional on the output having stayed unspent for one year, which removes exchange and payment churn and leaves
stored coins. Where survival never falls to one half, we report the half-life as a lower bound.

\subsection{Reaction to milestones}
We test whether dormant exposed coins moved to protected outputs more often after each of four milestones:
the NIST post-quantum standards (13 August 2024)~\cite{nist2024fips}, the Chaincode report (28 May
2025)~\cite{chaincode2025quantum}, Babbush et al.\ (30 March 2026)~\cite{babbush2026prxq} and the merge of BIP~361
(14 April 2026)~\cite{bip361}, plus a joint window around the last two. The outcome is the daily value of dormant
outputs of a treated class that were spent, weighted by the share of their transaction's output value that went to
hash-based outputs whose key or script had not appeared on the ledger by the end of that day. There are three
treated classes, never pooled: dormant \texttt{P2PK}, dormant \texttt{P2TR}, and dormant hash-based outputs whose
key or script was already public. The control is the same outcome for dormant hash-based outputs that were not
exposed, reweighted to each treated class's mix of creation year and value band (below \RefBandLo, \RefBandLo{} to \RefBandHi, and at least
\RefBandHi~BTC per output) at the month end before the window.

In plain terms, we compare dormant exposed value moving to fresh addresses in the four weeks after each milestone
against the four weeks before, benchmarked against matched unexposed dormant coins of the same age and value band so
ordinary market cycles cancel out. Each comparison takes 28 days before and 29 days from the milestone day, and a
first-week window. The estimator is
the Poisson pseudo-maximum-likelihood difference in differences of our study of key-compromise
disclosures~\cite{kumar2026coldstorage}, with the daily
log fee rate as a covariate whose slope may differ between treated and control series; confidence intervals and
$p$-values come from a moving-block bootstrap (\RefBootReps{} replications, blocks of \RefBootBlock{} days). The
$p$-values use the bootstrap standard error and the intervals its percentiles, so the two can disagree near the
threshold. An OLS
regression of the daily log ratio with Newey--West standard errors (\RefHacLags{} lags) is reported alongside. For each
test we report the minimum detectable effect at 80\% power, so that a null result reads as ``no reaction larger than
the minimum detectable effect''. The twelve primary tests (four milestones, three classes) are
corrected with Holm's method. Two further dates, the assignment of BIP~360 and the first public sunset
proposal~\cite{lopp2025proposal}, were added after we had seen monthly aggregates and are reported as exploratory.
Placebo estimates use \NPlaceboDates{} non-overlapping windows whose milestone day lies more than \RefPlaceboGap{} days
from every dated event. Any significant increase is re-estimated on a fixed cohort (outputs already dormant when the
window opens), without its largest transactions, and with the absolute daily bitcoin price return as a further covariate.

\subsection{Taproot exits}
For every transaction that spent a dormant \texttt{P2TR} output from January 2024 to November 2026, we divide the
dormant value across all of its outputs other than \texttt{OP\_RETURN}, in proportion to their value. Transactions
with at least \RefCjInputs{} inputs and at least \RefCjEqual{} outputs of one identical value of
\RefCjSats{}~satoshi or more are treated as CoinJoin-like and left out of the clustering. The remaining transactions
are grouped by the common-input heuristic (transactions that spend from a common script belong to one cluster) and,
in a second variant, also by common funding transactions. We report only the number of clusters, the share of
dormant \texttt{P2TR} value held by the largest one, three and five, and the Herfindahl index. The fresh-key test
asks what share of the value sent to hash-based outputs went to keys not yet public at the end of the spend day, and
through the cut.

\subsection{No-soft-fork constructions}
We scan every output and input from block \RefRqFiveStart{} to block \PinRqFive{} for bare nonstandard scripts of at
least \RefRqFiveMinBytes{} bytes and for \texttt{P2WSH} witness scripts of at least \RefRqFiveMinBytesWsh{} bytes with at least
\RefRqFiveMinSigs{} ECDSA signatures, decode each script, and classify it by its opcode profile against the published
QSB, PQB and PQSB constructions~\cite{levy2026qsb,fireblocks2026pqb,espresso2026pqsb}. For each we record value, size,
counted opcodes, spend weight and whether the spend executes signature-checking opcodes.

%% file: sections/results_validation.tex
\subsection{Validation against independent counts}
\label{sec:res:validation}

\textbf{Our key-level count reproduces the published counts.} duncan0k, who also wrote BIP~362, notes that this
reference count differs from the draft's \texttt{EXPOSED\_AT\_REST} level in both directions~\cite{duncan2026delving};
it is a check on the matching, not a BIP~362 count. At block \PinDuncan{} the unspent value of each output
type equals duncan0k's to the cent, except bare multisignature, which differs by less than a hundredth of a
bitcoin (Table~\ref{tab:crosscheck}). Our exposed total is \XcDuncanOursBtc~BTC against duncan0k's
\RefDuncanExposedBtc~BTC, a gap of \XcDuncanGapBtc~BTC or \XcDuncanGapPct\%. The type rows where we count less, \XcGrossShortBtc~BTC in all,
fit the two limits of our index; the \texttt{P2WSH} row, where we count more, fits our matching of scripts across
forms. We have not attributed the gap exactly. At block \PinShrid, our \texttt{P2PK}, \texttt{P2TR} and bare-multisignature
totals equal those of a second, address-level count~\cite{shridlock2026delving}, and our total under the same
address-level rule exceeds that count's stated floor by \XcShridGapBtc~BTC (\XcShridGapPct\%). On 30 November, the
address-level series of Bitcoin Years reports \RefBYearsNovThirtyBtc~BTC~\cite{bitcoinyears2026}; our address-level
count at block \PinTip{} is \XcNovAddrBtc~BTC.

\textbf{Matching keys, not addresses, adds little value but closes known gaps.} At block \PinDuncan, the full rule adds
\XcKeyUpliftBtc~BTC in \XcKeyUpliftOutputs{} outputs over counting only addresses that have themselves been spent
from. Filtering Taproot script keys to those followed by a signature-checking opcode changes the count by
\XcTapFilterOutputs{} outputs (\XcTapFilterBtc~BTC), and matching revealed leaf scripts against \texttt{P2SH} and
\texttt{P2WSH} commitments adds \XcTapCrossOutputs{} output. At block \PinSec, \XcWhaleShare\% of the value in outputs
of at least \RefBandHi~BTC is exposed under the full rule and \XcWhaleShareAddr\% under the address-level rule, which
reproduces our earlier estimate from address reuse alone~\cite{kumar2026coldstorage}.

\input{tables/table_crosscheck}

%% file: tables/table_crosscheck.tex
\begin{table*}[t]
\centering
\caption{Exposed value at block 975{,}019 by output type: this paper and duncan0k~\cite{duncan2026delving}, BTC. Unspent value is ours; duncan0k's equals it to the cent except bare multisignature (68.36).}
\label{tab:crosscheck}
\footnotesize
\setlength{\tabcolsep}{3pt}
\begin{tabular}{lrrrr}
\toprule
type & unspent & duncan0k & ours & difference \\
\midrule
\texttt{P2PKH} & 4{,}502{,}293.81 & 1{,}162{,}510.91 & 1{,}161{,}815.62 & $-$695.29 \\
\texttt{P2WPKH} & 8{,}310{,}066.71 & 2{,}137{,}831.72 & 2{,}137{,}826.03 & $-$5.69 \\
\texttt{P2SH} & 3{,}678{,}167.10 & 1{,}177{,}704.69 & 1{,}177{,}666.08 & $-$38.61 \\
\texttt{P2WSH} & 1{,}678{,}829.15 & 749{,}474.34 & 749{,}583.86 & $+$109.52 \\
\texttt{P2TR} & 222{,}545.28 & 222{,}545.28 & 222{,}545.28 & 0.00 \\
\texttt{P2PK} & 1{,}714{,}618.81 & 1{,}714{,}618.81 & 1{,}714{,}618.81 & 0.00 \\
bare multisig & 68.37 & 68.36 & 68.37 & $+$0.01 \\
other (\texttt{UNDETERMINED}) & 2{,}618.15 & -- & -- & -- \\
total & 20{,}109{,}207.36 & 7{,}164{,}754.12 & 7{,}164{,}124.05 & $-$630.07 \\
\bottomrule
\end{tabular}
\end{table*}

%% file: sections/results_series.tex
\subsection{The exposed stock, 2009--2026}
\label{sec:res:series}

\textbf{A little over a third of the supply sat in outputs whose key was already on the ledger.} At the cut, the
exposed stock held \ExpBtc~BTC, \ExpShare\% of the supply. Outputs whose level cannot be determined add
\UndetBtc~BTC; counting them as exposed would raise the share to \CeilShare\%. Because our matching misses some
routes (Section~\ref{sec:limits}), the share is a lower bound for on-chain exposure. The remaining \OnSpendShare\% of the supply is exposed only while
its own spend waits for confirmation.

\begin{figure*}[t]
\centering
\includegraphics[width=\textwidth]{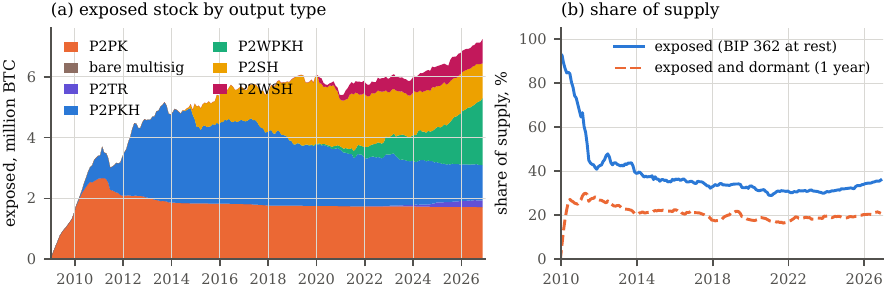}
\caption{(a) Exposed stock at each month end by output type, under BIP~362's \texttt{EXPOSED\_AT\_REST} level.
(b) The exposed stock as a share of the supply, and the part of it held in outputs unspent for at least a year.}
\label{fig:stock}
\end{figure*}

\textbf{Most of the exposed value sits behind hashes, not in formats that publish keys.} Hash-based outputs whose key or
script was already public hold \ExpHashMBtc~million~BTC, \ExpHashOfExp\% of the stock. \texttt{P2WPKH} is the largest
part, with \ExpWpkhMBtc~million~BTC, ahead of \texttt{P2PK} with \ExpPkMBtc~million (Fig.~\ref{fig:stock}a).
\texttt{P2TR} holds \ExpTrMBtc~million. Within the hash-based formats, \ExpPkhOfType\% of the value in \texttt{P2PKH}
outputs is exposed, and \ExpWshOfType\% of the value in \texttt{P2WSH} outputs.

\textbf{The exposed share fell until 2021 and has risen since.} It stood at \ExpShareDecNine\% at the end
of 2009, when nearly every output paid a public key, and reached its low of \ExpShareMin\% in \ExpShareMinMonth{}
(Fig.~\ref{fig:stock}b). It has climbed back since then; Bitcoin Years' address-level series shows the same low and
rise~\cite{bitcoinyears2026}. Between the end of 2023 and the cut, the exposed stock grew by \ExpChgMBtc~million~BTC
while the supply grew by \SupplyChgMBtc~million.

\textbf{The rise is in reused SegWit outputs, not in formats that publish keys.} Over those
\FlowMonths{} months, exposed \texttt{P2WPKH} value grew by \ExpChgWpkhMBtc~million~BTC and exposed \texttt{P2WSH}
value by \ExpChgWshMBtc~million. \texttt{P2TR} added \ExpChgTrMBtc~million. Exposed \texttt{P2PKH} and \texttt{P2SH}
value fell by \ExpDropPkhMBtc{} and \ExpDropShMBtc~million. Unspent \texttt{P2PKH} value fell by
\UnspDropPkhMBtc~million in the same period, while unspent \texttt{P2WPKH} value grew by \UnspChgWpkhMBtc~million.
Exposure fell in the legacy formats, and grew by more in the SegWit formats.

\begin{figure}[t]
\centering
\includegraphics[width=\columnwidth]{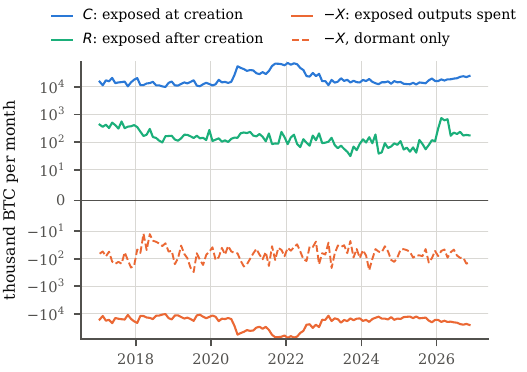}
\caption{Monthly flows into and out of the exposed stock from 2017: value exposed at creation ($C$), value exposed
after creation ($R$), and exposed value spent ($X$), all and dormant only. Symmetric log scale. Because spends
exceeded creation inflows by \FlowXMinusCMBtc~million~BTC in 2024--2026, post-creation exposure ($R$,
\FlowRMBtc~million~BTC) drove the net stock growth.}
\label{fig:flows}
\end{figure}

\textbf{The stock grows through outputs exposed in place, not through new payments to public keys.} The flows are
what the key-level series adds. From January 2024 to November 2026, \FlowCMBtc~million~BTC entered the stock at
creation, \FlowCHashShare\% of it as payments to hash-based keys or scripts that were already public, and
\FlowXMBtc~million~BTC left it (Fig.~\ref{fig:flows}). Exposed value spent exceeded value exposed at creation by
\FlowXMinusCMBtc~million~BTC. The stock grew because \FlowRMBtc~million~BTC became exposed after creation, when the key
or script an unspent output commits to appeared elsewhere on the ledger, for example in the spend of another output
paying the same key.

\textbf{The stock turns over fast, but its dormant core does not.} Only \FlowXDormMBtc~million~BTC of the outflow had
been unspent for a year. At the cut, \ExpDormMBtc~million~BTC of the exposed stock, \ExpDormOfExp\%, had not moved for
at least a year, and \FlowRDormMBtc~million~BTC of dormant value had become exposed in place since January 2024.

\textbf{Large outputs carry most of the exposed value.} Outputs of at least \RefBandHi~BTC hold
\BandGeHundredExpMBtc~million~BTC of the stock, \BandGeHundredOfExp\% of it, and \BandGeHundredExpOfBand\% of all
value in outputs of that size is exposed.

%% file: sections/results_survival.tex
\subsection{Format survival: value stays behind}
\label{sec:res:survival}

\begin{figure*}[t]
\centering
\includegraphics[width=\textwidth]{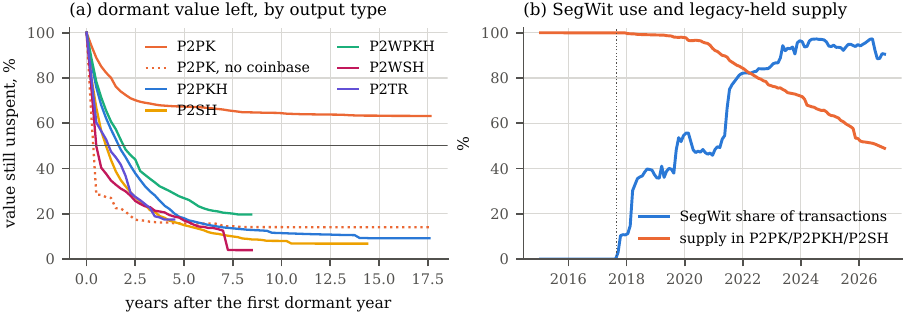}
\caption{(a) Share of value still unspent after a first dormant year, by output type, value-weighted Kaplan--Meier
estimates censored at the cut; the dotted \texttt{P2PK} curve leaves out coinbase outputs. (b) SegWit share of
transactions and the share of the supply held in \texttt{P2PK}, \texttt{P2PKH} and \texttt{P2SH} outputs, by month;
the dotted line marks SegWit activation.}
\label{fig:survival}
\end{figure*}

\textbf{Transactions moved to new output types within a few years; value did not.} SegWit, activated in August 2017,
reached half of all transactions in \SwFiftyMonth{} and nine in ten in \SwNinetyMonth{}
(Fig.~\ref{fig:survival}b). At the cut, \PreSegwitBtc{}~million~BTC, \PreSegwitShare\% of the supply, still sat in
\texttt{P2PK}, \texttt{P2PKH} or \texttt{P2SH} outputs; \LegacyShare\% sat in \texttt{P2PK} and \texttt{P2PKH} alone.
\texttt{P2SH} includes wrapped SegWit, so the first share overstates the value outside SegWit, but not the value in
formats created before it. The two measures differ in kind, a share of new transactions against a share of the
stock, and the gap between them is the finding: a format can carry most new transactions while old value stays
where it is.

\textbf{After a first dormant year, half of the stored value leaves within two years, but a tail stays for a
decade.} Conditional on a first dormant year, half of the value in \texttt{P2PKH} outputs was spent within
\CondHalfPkh~years, and half of the value in \texttt{P2WPKH} outputs within \CondHalfWpkh~years
(Fig.~\ref{fig:survival}a). Five years after the
dormant year, \CondFiveWpkh\% of the \texttt{P2WPKH} value and \CondFivePkh\% of the \texttt{P2PKH} value had not
moved; for \texttt{P2PKH}, \CondTenPkh\% was still in place after ten. Script formats empty faster:
\texttt{P2WSH} has a conditional half-life of \CondHalfWsh~years and \texttt{P2SH} of \CondHalfSh. Without the condition, pooled value half-lives are
days for every hash-based format, because exchange and payment flows dominate them.

\textbf{\texttt{P2PK} holds two populations.} Dormant \texttt{P2PK} value has not reached its half-life in
\CondPkMaxYears~years of observation: \CondTenPk\% of it was still unspent ten years after the dormant year, and
\CondPkCoinbasePct\% of that dormant value comes from coinbase outputs. Without coinbase outputs, dormant
\texttt{P2PK} value has a half-life of \CondHalfPkNoCb~years. The exposed \texttt{P2PK} stock is therefore, almost
entirely, early mining rewards that have never moved.

\begin{figure}[t]
\centering
\includegraphics[width=\columnwidth]{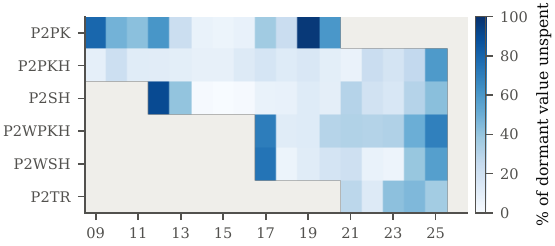}
\caption{Share of dormant value still unspent at the cut, by creation year and output type: value in outputs
that stayed unspent for a year after creation, value-weighted. Shaded cells: no such outputs.}
\label{fig:vintage}
\end{figure}

\textbf{Counting outputs misleads.} \texttt{P2TR} is now the most common output type, with \TrUtxoM~million unspent
outputs (\TrUtxoShare\% of all), yet it holds \TrBtc{}~BTC, \TrSupplyShare\% of the supply. Fig.~\ref{fig:vintage}
shows, for each creation year and type, the share of dormant value that was still unspent at the cut.

%% file: sections/results_milestones.tex
\subsection{Reaction to milestones}
\label{sec:res:milestones}

\begin{figure*}[t]
\centering
\includegraphics[width=\textwidth]{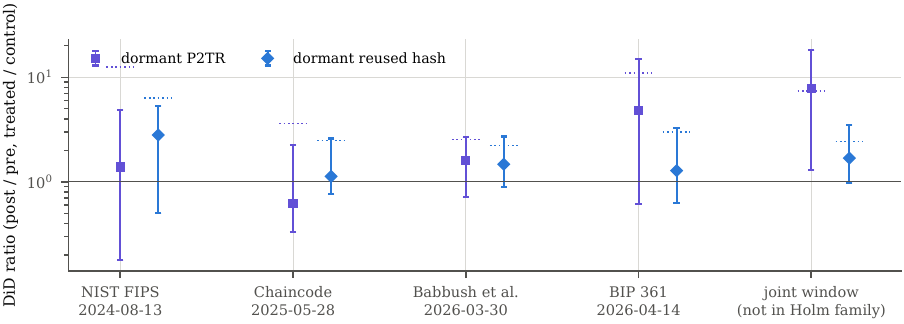}
\caption{Difference-in-differences ratios of protective outflows (post over pre, treated over control) at the four
pre-registered milestones and the joint window, with moving-block bootstrap 95\% intervals; dotted marks show each
cell's minimum detectable increase. \texttt{P2PK} cells are too sparse to estimate and are omitted. Log scale.}
\label{fig:milestones}
\end{figure*}

\textbf{No pre-registered test shows a change in protective outflows that survives correction.} After Holm's
correction, \MsHolmRejections{} of the \MsTests{} primary tests reject the null of no change
(Table~\ref{tab:milestones}, Fig.~\ref{fig:milestones}). The design detects only large changes: across the cells it
can estimate, the minimum detectable increase at 80\% power ranges from \MsMdeMin\% to \MsMdeMax\%. The intervals are
wide too, with upper ends reaching a ratio of \MsCiHiMax, so short-window tests alone do not rule out increases of
that size; however, the monthly stock series (Section~\ref{sec:res:series}) shows that exposed value rose by
\ExpChgMBtc~million~BTC over 2024--2026 rather than shrinking.

\textbf{Dormant \texttt{P2PK} coins almost never moved to protected outputs.} In each of the four primary
\texttt{P2PK} windows, dormant \texttt{P2PK} value reached a fresh hash-based output on at most \MsPkMaxDays{} days.
The estimator still returns numbers for such series, but they are driven by one or two transactions, so we report
the \MsSparseCells{} \texttt{P2PK} cells as too sparse to estimate. We set this reporting rule after seeing the first
estimates; the estimates themselves are in the released data. The result matches the survival analysis: the dormant
\texttt{P2PK} stock is mostly early mining rewards that have never moved.

\textbf{Dormant Taproot coins moved more after the BIP~361 merge, but within the range of quiet periods.} The
difference-in-differences ratio for dormant \texttt{P2TR} is \MsBipTrRatio{} ($p = \MsBipTrP$), and \MsBipTrHolm{}
after Holm's correction. In \PbTrBipCount{} of \PbTrN{} placebo windows without a dated event, the \texttt{P2TR}
estimate moved at least as far.

\textbf{The joint window around Babbush et al.\ and the BIP~361 merge shows the largest change, but not a robust
one.} Protective outflows of dormant Taproot coins rose by a ratio of \MsJointTrRatio{} against the control (95\%
interval \MsJointTrLo--\MsJointTrHi, $p = \MsJointTrP$), above the cell's minimum detectable increase of
\MsJointTrMde\%. Mean daily protective value went from \MsJointTrPreBtc~BTC to \MsJointTrPostBtc~BTC. Three checks
weaken it. The joint window was registered in advance but is not in the Holm family; adding it would give an
adjusted $p$ of \MsJointTrHolmThirteen. The regression of the daily log ratio with Newey--West errors gives
\MsJointTrHacRatio{} ($p = \MsJointTrHacP$). And in \PbJointTrCount{} of \PbJointTrN{} placebo windows of the same
length, the estimate moved at least as far. The ratio stays above one on a fixed cohort of coins already dormant
when the window opened (\RbJointTrFixedRatio) and with the daily price return as a covariate
(\RbJointTrPriceRatio), but falls to \RbJointTrDropTenRatio{} without the ten largest transactions.

\textbf{Total dormant spending moved more than protective spending.} Among the secondary outcomes, which are not
corrected for multiple testing, \ScSigCount{} of \ScCells{} cells have $p < 0.05$, \ScVinSigCount{} of them rises in total dormant spending
(Table~\ref{tab:secondary}). Total
dormant spending of reused-key outputs rose relative to the control after the NIST standards (\ScNistRhVinRatio,
$p = \ScNistRhVinP$) and after Babbush et al.\ (\ScBabbushRhVinRatio, $p = \ScBabbushRhVinP$); after the BIP~361
merge it rose for reused-key outputs (\ScBipRhVinRatio) and for dormant \texttt{P2TR} (\ScBipTrVinRatio). Protective
spending of the same classes did not rise significantly: holders moved more coins around these dates, but not
measurably more of them to fresh keys. The week-one windows show no significant change. Of the two dates added
after we had seen monthly aggregates, the first public sunset proposal shows a protective ratio of \XpSunsetRhRatio{}
($p = \XpSunsetRhP$) for reused-key outputs, which falls to \RbSunsetRhDropTenRatio{} without its ten largest
transactions; we report it as exploratory and not robust.

\input{tables/table_milestones}
\input{tables/table_secondary}

%% file: tables/table_milestones.tex
\begin{table}[t]
\centering
\caption{Protective outflows of dormant exposed coins around each milestone: PPML difference-in-differences ratio against reweighted unexposed dormant coins, 28 days before versus 29 days from the milestone, with the daily log fee rate as covariate. CI: moving-block bootstrap percentiles; $p$: from the bootstrap standard error, so the two can disagree near the threshold. Holm: adjusted over the twelve primary tests. MDE: minimum detectable increase at 80\% power. Too sparse: the treated series is positive on fewer than five days of the pre or post window (days shown). Milestones: NIST post-quantum standards, Chaincode report, Babbush et al., BIP~361 merge; joint: from 28 days before Babbush et al.\ to 28 days after the BIP~361 merge; reused: dormant hash-based outputs whose key or script was already public. $^*$Exploratory: BIP~360 number assignment, first public sunset proposal.}
\label{tab:milestones}
\footnotesize
\setlength{\tabcolsep}{2.5pt}
\begin{tabular}{llrcrrr}
\toprule
milestone & class & ratio & 95\% CI & $p$ & Holm & MDE \\
\midrule
NIST & \texttt{P2PK} & \multicolumn{3}{c}{too sparse (1/0 days)} & -- & -- \\
 & \texttt{P2TR} & 1.39 & [0.18, 4.87] & 0.72 & 1.0 & 1{,}154\% \\
 & reused & 2.81 & [0.50, 5.36] & 0.12 & 1.0 & 537\% \\
\addlinespace
Chaincode & \texttt{P2PK} & \multicolumn{3}{c}{too sparse (0/1 days)} & -- & -- \\
 & \texttt{P2TR} & 0.62 & [0.33, 2.26] & 0.30 & 1.0 & 263\% \\
 & reused & 1.13 & [0.76, 2.60] & 0.71 & 1.0 & 149\% \\
\addlinespace
Babbush & \texttt{P2PK} & \multicolumn{3}{c}{too sparse (1/2 days)} & -- & -- \\
 & \texttt{P2TR} & 1.60 & [0.71, 2.67] & 0.16 & 1.0 & 153\% \\
 & reused & 1.47 & [0.89, 2.72] & 0.18 & 1.0 & 123\% \\
\addlinespace
BIP~361 & \texttt{P2PK} & \multicolumn{3}{c}{too sparse (1/1 days)} & -- & -- \\
 & \texttt{P2TR} & 4.85 & [0.61, 14.94] & 0.064 & 0.77 & 993\% \\
 & reused & 1.28 & [0.63, 3.25] & 0.52 & 1.0 & 199\% \\
\addlinespace
joint & \texttt{P2PK} & \multicolumn{3}{c}{too sparse (1/2 days)} & -- & -- \\
 & \texttt{P2TR} & 7.78 & [1.30, 18.12] & 0.0042 & -- & 645\% \\
 & reused & 1.69 & [0.98, 3.51] & 0.10 & -- & 144\% \\
\addlinespace
BIP~360$^*$ & \texttt{P2PK} & \multicolumn{3}{c}{too sparse (6/0 days)} & -- & -- \\
 & \texttt{P2TR} & 1.05 & [0.40, 5.69] & 0.94 & -- & 564\% \\
 & reused & 0.72 & [0.39, 1.54] & 0.35 & -- & 164\% \\
\addlinespace
sunset prop.$^*$ & \texttt{P2PK} & \multicolumn{3}{c}{too sparse (0/1 days)} & -- & -- \\
 & \texttt{P2TR} & 1.48 & [1.09, 2.89] & 0.12 & -- & 102\% \\
 & reused & 2.81 & [1.23, 7.77] & 0.036 & -- & 299\% \\
\bottomrule
\end{tabular}
\end{table}

%% file: tables/table_secondary.tex
\begin{table}[t]
\centering
\caption{Week-one window and secondary outcomes, ratio ($p$), same estimator as Table~\ref{tab:milestones}; not corrected for multiple testing. Week 1: protective value, first eight days. All spent: all dormant spent value of the class, protective or not. All fresh: number of spends whose every output is fresh. Fresh at cut: protective value with freshness judged at the cut. \texttt{P2PK} cells are too sparse and omitted.}
\label{tab:secondary}
\footnotesize
\setlength{\tabcolsep}{2pt}
\begin{tabular}{llrrrr}
\toprule
milestone & class & week 1 & all spent & all fresh & fresh at cut \\
\midrule
NIST & \texttt{P2TR} & 1.96 (0.51) & 1.55 (0.48) & 0.65 (0.76) & 0.43 (0.34) \\
 & reused & 4.02 (0.052) & 2.61 (0.0031) & 0.26 (0.039) & 1.15 (0.86) \\
\addlinespace
Chaincode & \texttt{P2TR} & 0.76 (0.30) & 1.10 (0.72) & 0.43 (0.084) & 0.56 (0.26) \\
 & reused & 0.72 (0.26) & 1.19 (0.74) & 0.21 (0.11) & 0.28 (0.076) \\
\addlinespace
Babbush & \texttt{P2TR} & 0.57 (0.21) & 4.35 (0.21) & 0.89 (0.58) & 1.52 (0.36) \\
 & reused & 1.04 (0.90) & 3.29 (0.0077) & 1.24 (0.67) & 0.60 (0.16) \\
\addlinespace
BIP~361 & \texttt{P2TR} & 1.14 (0.61) & 15.61 (0.012) & 1.79 (0.079) & 5.83 (0.11) \\
 & reused & 0.90 (0.62) & 2.90 (0.027) & 1.35 (0.15) & 0.84 (0.77) \\
\bottomrule
\end{tabular}
\end{table}

%% file: sections/results_exits.tex
\subsection{Who spent dormant Taproot coins}
\label{sec:res:exits}

\begin{figure}[t]
\centering
\includegraphics[width=\columnwidth]{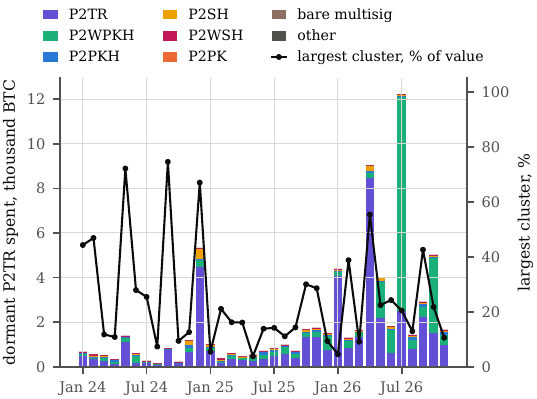}
\caption{Dormant \texttt{P2TR} value spent each month from January 2024, allocated to the output types of the
spending transactions in proportion to output value, and the share of each month's value spent by its largest
common-input cluster (right axis).}
\label{fig:exits}
\end{figure}

\textbf{Spending of dormant Taproot coins grew with the dormant Taproot stock, and only modestly faster.} From May to
November 2026, \ExFocusBtc~BTC of dormant \texttt{P2TR} outputs were spent, in \ExFocusTxs{} transactions, or
\ExFocusPerMonthBtc~BTC a month against \ExBasePerMonthBtc~BTC in the \ExBaseMonths{} months before
(Fig.~\ref{fig:exits}). Over the same time the dormant \texttt{P2TR} stock more than doubled, from an average of
\ExBaseStockAvgBtc~BTC to \ExFocusStockAvgBtc~BTC. Per bitcoin of dormant stock, \ExFocusRatePct\% was spent each month
after the merge against \ExBaseRatePct\% before, a ratio of \ExRateStockRatio. The rate was already
\ExJanAprRatePct\% from January to April 2026, before and around the merge. One month, \ExPeakMonth, holds
\ExJulShareOfFocus\% of the value spent after the merge.

\textbf{Most of the value now goes to hash-based outputs, but mostly to keys that are already public.} After the
merge, \ExFocusToHashShare\% of the dormant value went to hash-based outputs, against \ExBaseToHashShare\% before;
\texttt{P2WPKH} alone took \ExFocusDestWpkh\%. Of the value sent to hash-based outputs, \ExFocusFreshDay\% went to keys
or scripts that had not appeared on the ledger by the end of the spend day, and \ExFocusFreshCut\% to ones still
unpublished at the cut. The remaining \ExFocusNotFreshDay\% went to keys that were already public, which leaves the
coins exposed. In \ExPeakMonth, \ExPeakDestWpkh\% of the value went to \texttt{P2WPKH} outputs and \ExPeakFreshDay\% of
the hash-bound value to fresh keys; the largest monthly surge (\ExPeakMonth, \ExJulShareOfFocus\% of post-merge
volume) therefore left almost all of those coins just as exposed.

\textbf{Concentration did not rise.} The common-input heuristic groups the transactions after the merge into
\ExFocusClustersA{} clusters, after setting aside \ExFocusCjTxs{} CoinJoin-like transactions that spent
\ExFocusCjBtc~BTC, against \ExBaseCjBtc~BTC in the longer period before. The three largest clusters spent
\ExFocusTopThreeA\% of the dormant value, the same share as before (\ExBaseTopThreeA\%); the five largest spent
\ExFocusTopFiveA\%, against \ExBaseTopFiveA\%. Adding common funding transactions merges clusters to
\ExFocusClustersB{} but leaves the top shares unchanged. The data fits neither extreme: the spending is neither confined to a few spenders nor a broad move to fresh keys.
The motive is not observable.

%% file: sections/results_nofork.tex
\subsection{No-soft-fork constructions on mainnet}
\label{sec:res:nofork}

\textbf{The three constructions work on mainnet, at a scale too small to matter for exposure.} From block
\RefRqFiveStart{} to block \PinRqFive{} (\PcDate{}) we find \NfBareOutputs{} bare nonstandard outputs that match the
QSB, PQB and PQSB-legacy scripts and \NfSegwitSpends{} spends of PQSB-segwit locks across \NfDistinctWshLengths{}
witness-script lengths through standard \texttt{P2WSH} relay (Table~\ref{tab:nofork}). Together they carried
\NfTotalBtc~BTC. The first PQSB-segwit spend is in block \NfFirstSegwitHeight; activity peaked on 8 and 9~December
with \NfDecEightSpends{} and \NfDecNineSpends{} spends (\NfDecEightNineSpends{} across those two days). The spends
used \NfSegwitVbytes{}~vB, about \NfBlockEquiv{} full blocks, to move \NfSegwitBtc~BTC; the median input was
\NfSegwitMedianSats~satoshi.

\textbf{Each PQSB-segwit spend uses the full opcode budget, and every spend executes ECDSA checks.} Every PQSB-segwit
spend sits at Bitcoin's consensus limit of \NfOpLimit{} counted operations (including a variant that reaches \NfOpLimit{} through the counted keys of \texttt{OP\_CHECKMULTISIGVERIFY}). Every script in the census contains
signature-checking opcodes, and every spend executed them:
the constructions read the transaction digest through \texttt{OP\_CHECKSIG}, and the hybrid variants add an ordinary
signature. In PQSB, the keys that the distance puzzle checks are computed for each spend from its digest.

\textbf{That puts them in the path of both sunset phases.} BIP~361's Phase~A permits sends only to post-quantum output
types, so it would stop the creation of new locks of all three kinds, which are \texttt{P2WSH} or bare scripts. Its
Phase~B tightens the verification of ECDSA and Schnorr signatures behind a rescue protocol in which the holder proves
knowledge an attacker would lack~\cite{bip361}. The draft does not say how that applies to signature checks used for
introspection. A PQSB holder's secrets can all come from one seed~\cite{espresso2026pqsb}, but the keys that the
distance puzzle checks are computed from the transaction digest and nobody holds their private keys, so a proof of
how a key was derived does not apply to them. Because these schemes repurpose ECDSA \texttt{OP\_CHECKSIG} for transaction introspection, a sunset that tightens
ECDSA would break them unless it makes an explicit exception.

\textbf{The one-time property has already been broken in use.} Across the \NfDistinctLocks{} distinct PQSB-segwit
locks spent by block \PinRqFive{}, \NfDoubleSpentLocks{} locks were spent more than once (\NfRepeatSpends{} repeat
spends, with one lock spent \NfMaxSpendsLock{} times). Each repeat spend publishes a second set of openings for the
same hash commitments, which the construction's authors note breaks its forgery bound~\cite{espresso2026pqsb}. In
addition, \NfReusedLocks{} locks were paid more than once, leaving \NfReusePayments{} unspent outputs
(\NfReuseSats~satoshi), \NfReuseAfterSpend{} of which arrived after the lock's first spend. Under BIP~362, those
outputs are \texttt{EXPOSED\_AT\_REST}, and the \NfBareUnspent{} bare outputs still unspent are \texttt{UNDETERMINED}.

\textbf{Where the value went.} The transactions that spent PQSB-segwit locks created \NfDestNonOpret{} outputs other
than \texttt{OP\_RETURN}; \NfDestTr{} of them (\NfDestTrShare\%) are \texttt{P2TR}, whose key is on the ledger from
the moment it is created. \texttt{P2TR} outputs also received \NfDestTrValShare\% of the non-\texttt{OP\_RETURN}
output value, ahead of \texttt{P2WPKH} at \NfDestWpkhValShare\%.

\input{tables/table_nofork}

%% file: tables/table_nofork.tex
\begin{table*}[t]
\centering
\caption{No-soft-fork constructions on mainnet, blocks 958{,}000 to 980{,}056. Bare rows count outputs; \texttt{P2WSH} rows count spends. Script: bare locking script or witness script, bytes. Value in satoshi; spend: median spend size, vB.}
\label{tab:nofork}
\footnotesize
\setlength{\tabcolsep}{2.5pt}
\begin{tabular}{llrrrrr}
\toprule
construction & form & script & n & value & spend & first block \\
\midrule
QSB & bare & 9{,}923 & 5 & 370{,}000 & 1{,}322 & 958{,}306 \\
PQB prototype & bare & 4{,}887 & 2 & 91{,}607 & 1{,}596 & 970{,}187 \\
PQB prototype & bare & 4{,}908 & 11 & 504{,}050 & 1{,}577 & 972{,}666 \\
PQB & bare & 4{,}696 & 20 & 1{,}011{,}339 & 1{,}554 & 975{,}813 \\
QSB-like, incl.\ PQSB-legacy & bare & 8{,}623--9{,}999 & 7 & 472{,}712 & 1{,}748 & 977{,}209 \\
PQSB-segwit & \texttt{P2WSH} & 2{,}165 & 3 & 155{,}617 & 1{,}120 & 978{,}237 \\
PQSB-segwit & \texttt{P2WSH} & 2{,}205 & 1 & 31{,}559 & 1{,}130 & 978{,}456 \\
PQSB-segwit & \texttt{P2WSH} & 1{,}985 & 5{,}459 & 16{,}542{,}435 & 1{,}072 & 978{,}542 \\
PQSB-segwit & \texttt{P2WSH} & 2{,}629 & 1 & 48{,}672 & 1{,}173 & 978{,}653 \\
PQSB-segwit & \texttt{P2WSH} & 2{,}176 & 1 & 5{,}000 & 1{,}076 & 979{,}034 \\
PQSB-segwit & \texttt{P2WSH} & 3{,}595 & 1 & 38{,}879 & 1{,}415 & 979{,}112 \\
PQSB-segwit & \texttt{P2WSH} & 2{,}686 & 49 & 1{,}569{,}538 & 1{,}192 & 979{,}214 \\
PQSB-segwit & \texttt{P2WSH} & 2{,}526 & 1 & 15{,}000 & 1{,}213 & 979{,}222 \\
PQSB-segwit & \texttt{P2WSH} & 2{,}848 & 6 & 106{,}981 & 1{,}284 & 979{,}426 \\
PQSB-segwit & \texttt{P2WSH} & 2{,}036 & 2 & 18{,}545 & 1{,}077 & 979{,}538 \\
\bottomrule
\end{tabular}
\end{table*}

%% file: sections/discussion.tex
\section{Discussion}
\label{sec:discussion}

\textbf{Most exposed value sits behind reused hashes, and the stock grew as keys were revealed.} At the \PinDate{}
cut, \ExpHashOfExp\% of exposed value sat in hash-based outputs whose key or script was public because the same key or
script appeared elsewhere on the ledger. That part of the stock needs no new output type to shrink: a wallet that does
not reuse addresses keeps its hash-based outputs at the \texttt{EXPOSED\_ON\_SPEND} level. A migration plan that
counts only the formats that publish keys, \texttt{P2PK} and \texttt{P2TR}, misses most of the exposed value.

\textbf{Dormant coins set the pace of any migration.} At the cut, \ExpDormMBtc~million~BTC of the exposed stock had not
moved for a year. Stored value in the common formats halves within about two years, but a tail stays for a decade,
and dormant \texttt{P2PK} value barely moves at all. Transactions changed format within a few years of SegWit, but
value did not, so migration measured in transactions will look faster than migration measured in value. The dormant
\texttt{P2PK} stock, mostly early mining rewards, almost never moved to protected outputs around the milestones,
and BIP~361's authors know of no rescue protocol for it.

\textbf{Holders moved more coins around the milestones, but not measurably more of them to safety.} Total dormant
spending of reused-key outputs rose after three milestones, and dormant Taproot spending after the BIP~361 merge,
while protective spending showed no change that survives correction. After the merge, most of the dormant Taproot
value that reached hash-based outputs went to keys that were already public. Moving coins is not the same as
protecting them.

\textbf{The constructions that need no soft fork are a fallback with conditions.} They work on mainnet today, but
each spend executes ECDSA checks, and \NfDoubleSpentLocks{} one-time locks have already been spent more than once on
mainnet. A sunset that tightens ECDSA verification would need to say how it treats these checks, and any payment that
reaches a spent lock can be recovered only by breaking the one-time bound.

\subsection{Post-cut observation: 1--13 December 2026}
\label{sec:postcut}

Immediately after our \PinDate{} primary cut, the U.S.\ National Security Agency urged an immediate push toward
post-quantum cryptography on 2~December~\cite{nsa2026pqc}, followed by Bitcoin developer priority and upgrade-design
statements on 3 and 7~December~\cite{delving2026joint,poinsot2026design}. To check whether those events shifted the
exposed stock, we extend our exact key-level checkpoint across the \PcDays{} full UTC days from 1 to \PcDate{}
(block~\PcTip{}), keeping this check strictly descriptive and outside the pre-registered tests (Table~\ref{tab:postcut}).

\textbf{The exposed stock fell sharply, driven almost entirely by large outputs in reused hash-based formats.} After
ticking up to \PcDecOneExpShare\% on 1~December (the day before the advisory), the exposed stock fell from its
\PinDate{} baseline (\ExpShare\%) by \PcDecNineDropBtc~BTC through 9~December (block~\PcDecNineTip{},
\PcDecNineExpShare\%) and by \PcDropBtc~BTC (\PcDropPp{}~percentage points) through \PcDate{}, ending at
\PcExpMBtc~million~BTC (\PcExpShare\% of the supply). Reused hash-based formats accounted for
\PcHashDropBtc~BTC (\PcHashShareOfDrop\%) of the net decline, led by \texttt{P2SH} (\PcShDropBtc~BTC) and
\texttt{P2PKH} (\PcPkhDropBtc~BTC). Outputs of at least \RefBandHi~BTC accounted for \PcGeHundredDropBtc~BTC
(\PcGeHundredShareOfDrop\% of the drop), lowering the exposed share of that size band from \BandGeHundredExpOfBand\%
to \PcGeHundredExpOfBand\%, whereas outputs below \RefBandLo~BTC accounted for \PcLtOneDropBtc~BTC (\PcLtOneShareOfDrop\% of the drop).

\textbf{Early \texttt{P2PK} and dormant coins barely moved, and late \texttt{P2TR} outflows coincide with a wallet
disclosure.} \texttt{P2PK} fell by \PcPkDropBtc~BTC (\PcPkDropPct\%)---virtually all from \PcPkCbOutputs{} early coinbase outputs
of \RefSubsidyInitialBtc~BTC from 2009--2010---\PcPkCbFreshPct\% of whose coinbase value went to fresh hash-based
outputs (\PcPkCbWshPct\% \texttt{P2WSH}, \PcPkCbWpkhPct\% \texttt{P2WPKH}); \PcPkRemPct\% of
\texttt{P2PK} (\PcPkMBtc~million~BTC) remained unspent. \texttt{P2TR} fell by \PcTrDropBtc~BTC (\PcTrDropPct\%):
\PcTrPreLedgerDropBtc~BTC through 9~December and \PcTrPostLedgerDropBtc~BTC during 10--13~December, after an unrelated
10~December hardware-wallet Taproot key-reuse disclosure~\cite{ledger2026taproot} prevents attributing late
\texttt{P2TR} outflows solely to
post-quantum concern. Even after this wave, \PcDormMBtc~million~BTC of the remaining exposed stock (\PcDormOfExp\%)
had not moved for a year.

Together with our study of wallet vulnerability disclosures~\cite{kumar2026coldstorage}, the post-cut check sharpens
both lessons of the primary series: distant technical milestones drew no detectable move to fresh keys, whereas an
acute advisory coincided with rapid rotation of large reused hash-based holdings, showing both that address-reuse
exposure can shrink without a soft fork and that roughly a third of the supply stays behind.

\input{tables/table_postcut}

\input{sections/discussion_limits}

%% file: tables/table_postcut.tex
\begin{table}[t]
\centering
\caption{Post-cut key-level exposed stock (\texttt{EXPOSED\_AT\_REST}, BTC) at the 30~November cut (block 978{,}255), 9~December (block 979{,}480, before the 10~December hardware-wallet Taproot alert~\cite{ledger2026taproot}) and 13~December (block 980{,}056). Bare multisignature ($<$70~BTC) is included in the total. Descriptive only; outside the pre-registered tests.}
\label{tab:postcut}
\footnotesize
\setlength{\tabcolsep}{2.5pt}
\begin{tabular}{lrrrr}
\toprule
subset & 30~Nov & 9~Dec & 13~Dec & change \\
\midrule
\texttt{P2PK} & 1{,}714{,}469 & 1{,}694{,}269 & 1{,}694{,}219 & $-$20{,}250 \\
\texttt{P2TR} & 217{,}940 & 188{,}109 & 169{,}376 & $-$48{,}564 \\
\texttt{P2PKH} & 1{,}160{,}023 & 1{,}148{,}647 & 980{,}826 & $-$179{,}198 \\
\texttt{P2WPKH} & 2{,}200{,}232 & 2{,}156{,}335 & 2{,}157{,}096 & $-$43{,}136 \\
\texttt{P2SH} & 1{,}145{,}645 & 890{,}262 & 583{,}940 & $-$561{,}705 \\
\texttt{P2WSH} & 797{,}389 & 767{,}512 & 771{,}967 & $-$25{,}422 \\
\midrule
total exposed & 7{,}235{,}766 & 6{,}845{,}201 & 6{,}357{,}488 & $-$878{,}277 \\
share of supply (\%) & 35.96 & 34.02 & 31.59 & $-$4.37 \\
outputs $\ge$ 100~BTC & 4{,}157{,}426 & 3{,}792{,}855 & 3{,}347{,}368 & $-$810{,}058 \\
dormant ($\ge$ 1~yr) & 4{,}189{,}968 & 3{,}876{,}029 & 3{,}608{,}680 & $-$581{,}288 \\
\bottomrule
\end{tabular}
\end{table}

%% file: sections/discussion_limits.tex
\subsection{Limitations}
\label{sec:limits}

\textbf{The exposed stock is a lower bound for on-chain disclosure and says nothing about disclosure elsewhere.} Keys
seen only as a hash in one serialization, and Taproot internal keys, are not matched. Where we count less than
duncan0k, the shortfall is \XcGrossShortBtc~BTC, which suggests these limits concern hundreds of bitcoin, not
millions, but the comparison does not bound them. Keys shared off the ledger, through extended public keys, wallet services
or other chains, are invisible to us, as is exposure while a spend waits in the mempool. Nonstandard outputs are
reported as \texttt{UNDETERMINED}, not counted.

\textbf{A protective move is a measured destination, not a measured intention.} The outcome counts value sent to
hash-based outputs whose key had not appeared by the end of the day. That is what a holder moving to safety would
do, and it is also what an ordinary payment to a new address does. The difference-in-differences design compares
exposed with unexposed dormant coins to remove the second, but it cannot tell a deliberate rotation from a sale.
Dormancy is measured per output, not per holder.

\textbf{The milestone dates are publication dates.} Holders may have learned of each milestone earlier, from previews
or discussion, or later. Windows of four weeks and the first-week check are meant to cover both, but a reaction spread
over months would not be detected.

\textbf{Clusters are heuristics.} Common-input clustering can join unrelated spenders (for example in collaborative
transactions that our CoinJoin rule misses) and split one holder who never co-spends. We report only cluster counts
and concentration, which both errors move in known directions.

\textbf{Events after the cut are outside the tests.} The pre-registered windows end with November 2026, so nothing
that moved after block \PinTip{} enters an econometric estimate. Both the descriptive post-cut check
(Section~\ref{sec:postcut}) and the census of no-soft-fork constructions stop at block \PinRqFive{} (\PcDate{}).

%% file: sections/conclusion.tex
\section{Conclusion}
\label{sec:conclusion}

We measured Bitcoin's quantum-exposed supply at the key level for every month from 2009 to November 2026. At the
\PinDate{} cut, \ExpShare\% of the supply sat in outputs whose key or script was on the ledger, a share that had risen
since \ExpShareMinMonth{}, mostly in reused SegWit outputs. No pre-registered milestone test showed a change in
protective outflows that survives correction, and the largest change, in the joint window around the BIP~361 merge,
is not robust. In a descriptive check through \PcDate{}, after a U.S.\ government advisory and developer statements,
large outputs and reused hash-based formats drove an \PcDropBtc~BTC drop to \PcExpShare\%, while \PcPkRemPct\% of
\texttt{P2PK} remained unspent. Before any sunset, reducing exposure starts with address reuse, and dormant coins
still anchor roughly a third of the supply. Code and aggregate data are at
\url{https://github.com/bitcoindatalabs/pq-exposure-migration}.